\documentclass[lettersize,journal]{IEEEtran}
\usepackage{amsmath,amsfonts}
\usepackage{amssymb}
\usepackage{amsmath}
\usepackage{algorithmic}
\usepackage{algorithm}
\usepackage{array}
\usepackage{orcidlink}
\usepackage[caption=false,font=normalsize,labelfont=sf,textfont=sf]{subfig}
\usepackage{textcomp}
\usepackage{stfloats}
\usepackage{url}
\usepackage{verbatim}
\usepackage{graphicx}
\usepackage{cite}
\usepackage{amsthm}
\usepackage{enumitem}
\newtheorem{proposition}{Proposition}


\begin{document}

\title{OC-DOA: Lightweight CNN Framework Using Orthogonal Coefficient Supervision for High-Accuracy Off-grid DOA Estimation}

\author{Fengyu~Chen\orcidlink{0009-0000-9082-780X}, Haotian~Fang\orcidlink{0009-0002-0073-3573}, and Aifei~Liu\orcidlink{0000-0002-9317-8013}%
\thanks{This work was supported by the XJTLU Research Development Funding under Grant RDF-25-01-053. (Corresponding author: Aifei Liu.)}%
\thanks{Fengyu Chen, Haotian Fang, and Aifei Liu are with the Academy of Artificial Intelligence and Advanced Technology, Xi'an Jiaotong-Liverpool University, Taicang, Suzhou 215412, China (e-mail: aifei.liu@xjtlu.edu.cn).}%
}
\maketitle

\begin{abstract}
Many existing deep learning (DL)-based direction-of-arrival (DOA) methods formulate supervision in the angular domain using discretized spatial spectra or labels, making their output dependent on angular discretization. This results in limited DOA estimation accuracy due to grid error and leads to a complex DL network with a high-dimensional output. To address this issue, this paper proposes a lightweight CNN framework using orthogonal coefficient supervision for high-accuracy off-grid DOA estimation, termed OC-DOA. The core idea is to transform the learning target(i.e., label) from conventional angular spectra into a canonical orthogonal coefficient vector derived from the sampled array manifold matrix. In particular, we first sample $M$ angles within the field-of-view (FOV) of the array to construct a sampled array manifold matrix, whose unique QR decomposition provides a Q matrix that serves as the orthogonal basis. Then, we build a composite steering vector involving the DOAs of sources. Afterwards, the composite steering vector is projected onto the aforementioned orthogonal basis to obtain the orthogonal coefficient vector. Correspondingly, an OC-DOA predictor is developed to learn the orthogonal coefficient vector from array covariance matrix-based inputs using one-Dimensional-Convolutional Neural Network (1D-CNN) backbone, where a linear projection (LP) layer is introduced for representation alignment and a channel attention (CA) module is employed for adaptive feature refinement. Afterwards, the predicted coefficient vector is used to reconstruct the composite steering vector, from which a Hankel data matrix is constructed to extract the signal subspace, followed by ESPRIT-based DOA estimation. 

It is noted that the orthogonal coefficient vector has a dimension equal to the number of antennas, overcoming the high-dimension problem of the conventional CNN output and resulting in a lightweight network with better generalization. Moreover, since ESPRIT-based DOA estimation is grid-free, the proposed OC-DOA overcomes the aforementioned angular discretization problem and thus achieves high estimation accuracy.

Ablation studies are conducted to validate the effectiveness of the orthogonal coefficient supervision and the proposed predictor architecture. Extensive Monte Carlo simulations under varying SNR levels, snapshot counts, DOA separations, source-power ratios, multiple-source conditions, and array phase errors demonstrate that the proposed method outperforms the other deep learning (DL)-based baselines while achieving a better accuracy–efficiency trade-off than the conventional MUSIC method.

\end{abstract}


\section{Introduction}

Direction-of-arrival (DOA) estimation using sensor arrays is a fundamental technology for locating signal sources in radar, sonar, and wireless communication systems~\cite{VanTrees2002,Schmidt1986,Roy1989,Krim1996}. With the rapid development of automotive radar, intelligent sensing, and 5G/6G massive multiple-input multiple-output (MIMO) systems, DOA estimation is required to achieve higher accuracy and robustness under increasingly complex operating conditions. However, practical scenarios often involve low signal-to-noise ratios (SNRs), limited snapshots, closely spaced sources, varying source numbers, and array imperfections, which significantly degrade the reliability of DOA estimation methods.

Despite decades of development, robust DOA estimation under adverse conditions remains challenging. Classical subspace-based methods, such as MUSIC and ESPRIT, exploit the orthogonality between the signal and noise subspaces to achieve high-resolution DOA estimation~\cite{Schmidt1986,Roy1989}. Their performance, however, relies on sufficiently accurate covariance and signal subspace estimation, which may deteriorate under low SNR or limited snapshots. Sparse reconstruction methods provide another class of high-resolution solutions by exploiting the spatial sparsity of incident sources, but typically involve iterative optimization and careful model formulation~\cite{Yang2014SPA,Tang2013Gridless}. In practical measurements, covariance estimates obtained from noisy and limited observations may suffer from increased uncertainty and distorted spatial structures, making reliable DOA estimation difficult.

Recently, deep learning (DL) has provided a data-driven alternative for DOA estimation by learning nonlinear mappings from covariance-related observations or raw array measurements to spatial spectra or angular parameters~\cite{Papageorgiou2021,Chong2025,Chen2024}. Existing DL-based approaches generally follow several paradigms, including covariance-to-spectrum mapping networks~\cite{Papageorgiou2021,Chong2025,DNN_Liu2018}, covariance-to-DOA regression architectures~\cite{Regression_xiong,Extended_regress_Aifei2025}, and raw-signal learning frameworks that directly exploit received array measurements~\cite{Chen2024,IQ_Chen2026}. Considerable effort has also been devoted to improving feature extraction through more advanced network architectures and attention mechanisms~\cite{Chen2025}. For example, Du et al.~\cite{Du2025} employed a nested U-shaped network to extract multi-scale local and global features from covariance matrices and formulated DOA estimation as an on-grid multi-label classification problem. These studies demonstrate the potential of DL for robust DOA estimation under challenging signal conditions.

In addition to network architecture, the choice of supervision target (i.e., the learning label) plays an important role in DL-based DOA estimation. A large class of existing methods represents the angular space using discretized spatial spectra, including 0--1 hard labels
~\cite{Papageorgiou2021} and Gaussian soft labels~\cite{Gaussian_label}. Increasing the angular resolution of such representations requires a finer grid and correspondingly increases the output dimensionality, while off-grid sources may introduce grid-mismatch errors. Recent studies have therefore explored alternative output representations. Jiang et al.~\cite{Jiang2026}, for example, introduced a pseudo-spatial spectrum (PSS), in which the angular-grid index represents the integer component of the DOA and the corresponding amplitude encodes its fractional component, thereby enabling off-grid estimation. Nevertheless, such spectrum-based representations remain indexed by a discretized angular domain, and their dimensionality is therefore associated with the adopted angular discretization.

Another line of research incorporates physical signal structures and prior models into learning-based DOA estimation. Model-driven approaches embed
signal models or iterative sparse recovery procedures into trainable architectures for off-grid DOA estimation~\cite{Su2023,Xu2024MDDOA,Shlezinger2023MBDL}, while gridless sparse reconstruction methods formulate DOA estimation directly in continuous parameter spaces~\cite{Yang2014SPA,Tang2013Gridless}. Compared with grid-based formulations, these approaches avoid the discretization-induced grid mismatch~\cite{Zhou2026}. Structured intermediate representations have also been incorporated into DL-based estimators. Wu et al.~\cite{Wu2024} developed a residual-attention-network-based covariance reconstruction framework with transfer learning for gridless DOA estimation, where the reconstructed structured covariance information is subsequently processed using conventional gridless estimators. Lv et al.~\cite{Lv2024} proposed a dual-stream reconstruction network to recover a full-rank signal covariance matrix directly from received signals and employed a Toeplitz vector derived from the ideal covariance matrix as the training target, followed by signal-subspace extraction and ESPRIT-based DOA recovery. These studies demonstrate the effectiveness of combining data-driven learning with physically structured intermediate representations.

From a signal-processing perspective, classical subspace-based methods further demonstrate the importance of structured representations in array processing. Orthogonal structures can preserve essential signal information in array manifolds~\cite{Yoon2006}, while the orthogonality between signal and noise subspaces forms the basis of high-resolution DOA estimation~\cite{Schmidt1986,Roy1989}. The performance of ESPRIT-like methods is also strongly affected by the accuracy of the estimated signal subspace~\cite{Sartori2024}. Related manifold-based formulations further indicate that array responses can be represented through structured basis expansions~\cite{Belloni2007ManifoldSeparation}. These observations suggest that the design of the learning representation itself, rather than solely increasing predictor capacity, provides another direction for improving learning-based DOA estimation.

However, existing learning targets are predominantly constructed in the angular domain or from covariance-domain intermediate quantities. Angular representations are either dependent on angular discretization or require special output formulations for off-grid estimation, whereas covariance-reconstruction approaches are designed primarily to recover statistical structures required by subsequent estimators. In contrast, a canonical orthogonal coefficient vector derived directly from the sampled array manifold and used as the supervision target for DL-based DOA estimation has not been sufficiently investigated. Such a representation provides a compact learning space whose dimensionality is determined by the physical array dimension rather than the angular-grid resolution. Motivated by this observation, this work develops a canonical orthogonal coefficient vector as a physically structured and grid-independent supervision target for high-accuracy DOA estimation.

The main contributions of this work are summarized as follows. 
\begin{enumerate}

    \item A canonical orthogonal coefficient vector is derived from the unique QR decomposition of the sampled array manifold matrix. Unlike conventional angular-grid-dependent supervision, the proposed supervision provides a compact, physically structured learning space while preserving essential DOA-related information. Since the supervision dimension is two times of the physical array dimension rather than the angle grid, the proposed framework provides a grid-independent lightweight learning paradigm for  DOA estimation.

    \item An orthogonal coefficient supervision framework using 1D-CNN backbone is developed to learn the proposed coefficient vector from array covariance-based input. A Linear Projection Layer (LP) is incorporated in the 1D-CNN to align the covariance-based input with the orthogonal coefficient space, while a channel attention module (CA) is employed to enhance discriminative feature extraction.

    \item The predicted orthogonal coefficients are projected back to reconstruct the composite steering vector containing the source DOA information. A Hankel matrix is subsequently constructed from the reconstructed steering vector, and singular value decomposition (SVD) is applied to estimate the signal subspace, from which the DOAs are estimated using ESPRIT. The integration of coefficient supervision and ESPRIT formulation enables the OC-DOA with off-grid DOA estimation, significantly improving estimation accuracy. 
\end{enumerate}

The remainder of this paper is organized as follows. Section~\ref{sec:background} describes the array signal model, steering vector, and covariance matrix. Section~\ref{sec:theoretical basis} develops the canonical orthogonal representation of the steering vector, which serves as the theoretical basis of the proposed OC-DOA. Section~\ref{sec:method} presents the proposed OC-DOA framework, including the orthogonal coefficient supervision strategy, DL architecture, and ESPRIT-based DOA recovery procedure. Section~\ref{sec:simulation_results} presents the ablation studies and extensive simulation results. Finally, Section~\ref{sec:conclusion} concludes the paper.

\section{Background}
\label{sec:background}


Consider an array consisting of $M$ sensors receiving $K$ narrowband far-field source signals from directions
$\boldsymbol{\theta}=[\theta_1,\theta_2,\ldots,\theta_K]^T$.
At the $t$-th snapshot, the received array signal is modeled as:

\begin{equation}
\mathbf{x}(t)=\mathbf{A}(\boldsymbol{\theta})\mathbf{s}(t)+\mathbf{n}(t),
\end{equation}
where $\mathbf{x}(t)\in\mathbb{C}^{M}$ is the received signal vector,
$\mathbf{s}(t)\in\mathbb{C}^{K}$ denotes the source signal vector,
$\mathbf{n}(t)\in\mathbb{C}^{M}$ represents additive white Gaussian noise,
and $\mathbf{A}(\boldsymbol{\theta})$ is the array steering matrix.

The corresponding steering matrix is therefore defined as:

\begin{equation}
\mathbf{A}(\boldsymbol{\theta})
=
\left[
\mathbf{a}(\theta_1),
\mathbf{a}(\theta_2),
\ldots,
\mathbf{a}(\theta_K)
\right],
\end{equation}
where $\mathbf{a}(\theta_k)$ is the steering vector of the $k$-th source, and it can be determined according to the array geometry and the DOA $\theta_k$.

The covariance matrix of the received array signal is defined as $
\mathbf{G}
=
\mathbb{E}
\left[
\mathbf{x}(t)\mathbf{x}^H(t)
\right],
$
where $\mathbb{E}[\cdot]$ denotes the expectation operator and $(\cdot)^H$ represents the Hermitian transpose. Substituting the signal model in (1) into the above expression yields

\begin{equation}
\mathbf{G}
=
\mathbf{A}(\boldsymbol{\theta})
\mathbf{G}_s
\mathbf{A}^H(\boldsymbol{\theta})
+
\sigma^2\mathbf{I},
\end{equation}
in which
$\mathbf{G}_s=\mathbb{E}[\mathbf{s}(t)\mathbf{s}^H(t)]$
is the source covariance matrix,
$\sigma^2$ denotes the noise power,
and $\mathbf{I}$ is the identity matrix.
This expression shows that the DOA information is embedded in the covariance matrix through the array steering vectors~\cite{VanTrees2002}.

In practice, only a finite number of snapshots are available. Therefore, the array covariance matrix is estimated using the sample covariance

\begin{equation}
\hat{\mathbf{G}}
=
\frac{1}{N}
\sum_{t=1}^{N}
\mathbf{x}(t)\mathbf{x}^H(t),
\end{equation}
where $N$ denotes the number of snapshots. The sample covariance matrix serves as the standard input representation for most covariance-based DOA estimation methods. The covariance matrix possesses an intrinsic Hermitian structure, that is $\hat{\mathbf{G}}
= \hat{\mathbf{G}}^{H}$.

In addition, the diagonal elements are dominated by the noise power. Therefore, a strictly upper triangular matrix is sufficient to characterize the off-diagonal covariance information for real-valued DL-based methods for DOA estimation. To preserve the spatial correlation associated with different sensor spacings, the retained covariance elements can be arranged according to their diagonal offsets. Specifically, the covariance feature vector is constructed as follows. For more details, see \cite{Chong2025}.

\begin{equation}\label{eq:input_vector}
\begin{aligned}
\mathbf{r}=\bigl[
&\hat{R}_{1,2},\hat{R}_{2,3},\ldots,\hat{R}_{M-1,M},\\
&\hat{R}_{1,3},\hat{R}_{2,4},\ldots,\hat{R}_{M-2,M},\;
\ldots,\;
\hat{R}_{1,M}
\bigr]^T.
\end{aligned}
\end{equation}

The resulting covariance vector has a dimension below.

\begin{equation}
L=\frac{M(M-1)}{2}.
\end{equation}
While the covariance vector provides a compact input representation, a large class of DL-based DOA estimators still defines the supervision target over a discretized angular domain, such as spatial spectra or angular labels, causing the output representation to depend on the angular-grid resolution. This motivates the construction of a structured supervision representation whose dimensionality is decoupled from angular discretization.

\section{Canonical orthogonal representation of steering vector: the theoretical basis of OC-DOA}
\label{sec:theoretical basis}
Let $\{\vartheta_m\}_{m=1}^{M}$ denote $M$ distinct sampled directions (i.e., angles) uniformly sampled over $[-60^\circ,60^\circ]$, where $M$ is also the number of array elements. 

The sampled array manifold matrix is constructed as
\begin{equation}
\mathbf{A}_{\mathrm{samp}}
=
\left[
\mathbf{a}(\vartheta_1),
\mathbf{a}(\vartheta_2),
\ldots,
\mathbf{a}(\vartheta_M)
\right].
\end{equation}
Since $\mathbf{A}_{\rm samp}$ possesses a Vandermonde structure with distinct generators and is nonsingular.
Its QR factorization can thus be written as
\begin{equation}
\mathbf{A}_{\rm samp}
=
\mathbf{Q}\mathbf{R},
\end{equation}
where $\mathbf{Q}$ is unitary,
$\mathbf{Q}^{H}\mathbf{Q}=\mathbf{I}$, and
$\mathbf{R}$ is upper triangular with $r_{ii}$ as its $i$-th diagonal element.

The uniqueness of the proposed canonical orthogonal representation follows from the standard uniqueness property of the QR factorization under a positive-diagonal convention~\cite{GolubVanLoan2013}.
For completeness, the result is stated below.
\begin{proposition}
\textbf{Canonical QR decomposition}:

Let $\mathbf{A}_{\rm samp}\in\mathbb{C}^{M\times M}$ be nonsingular.
The QR factorization $\mathbf{A}_{\rm samp}=\mathbf{Q}\mathbf{R}$ is
unique if $\mathbf{Q}$ is unitary and $\mathbf{R}$ is upper triangular
with positive real diagonal entries.
\end{proposition}

Therefore, \textbf{Proposition 1} ensures that $\mathbf{Q}$ defines a unique canonical orthogonal basis for representing the array manifold. The coefficient vector of a steering vector $\mathbf{a}(\vartheta)$ in this basis is defined as:
\begin{equation}
\boldsymbol{\beta}(\vartheta)
=
\mathbf{Q}^{H}\mathbf{a}(\vartheta),
\label{eq:single_direction_coefficient}
\end{equation}
where $\boldsymbol{\beta}(\vartheta)\in\mathbb{C}^{M}$ denotes the
orthogonal coefficient vector. Since $\mathbf{Q}$ is unitary, the
transformation is invertible, and the steering vector can be
reconstructed as:
\begin{equation}
\mathbf{a}(\vartheta)
=
\mathbf{Q}\boldsymbol{\beta}(\vartheta).
\label{eq:steering_reconstruction}
\end{equation}
Thus, $\boldsymbol{\beta}(\vartheta)$ provides a one-to-one coordinate
representation of $\mathbf{a}(\vartheta)$. Unlike a grid-dependent spatial spectra-based target, its dimension is fixed at $M$ and does not increase with the angle grid.

The canonical basis $\mathbf{Q}$ therefore defines a deterministic
and geometry-informed coefficient space for representing the array
manifold. Since $\mathbf{Q}$ is constructed from the sampled array
manifold and uniquely determined by the positive-diagonal QR
decomposition, the resulting coordinate system is independent of the
training data. In the following section, the orthogonal representation of a single steering vector in Eq. (\ref{eq:single_direction_coefficient}) is extended to multiple sources to construct the supervision labels used by OC-DOA.

\section{Proposed OC-DOA method}
\label{sec:method}

Building upon the theoretical framework established in Section~\ref{sec:theoretical basis},
this section presents the proposed orthogonal coefficient-driven DOA
estimation framework. 

\begin{figure*}[t]
    \centering
    \includegraphics[width=1.0\textwidth]{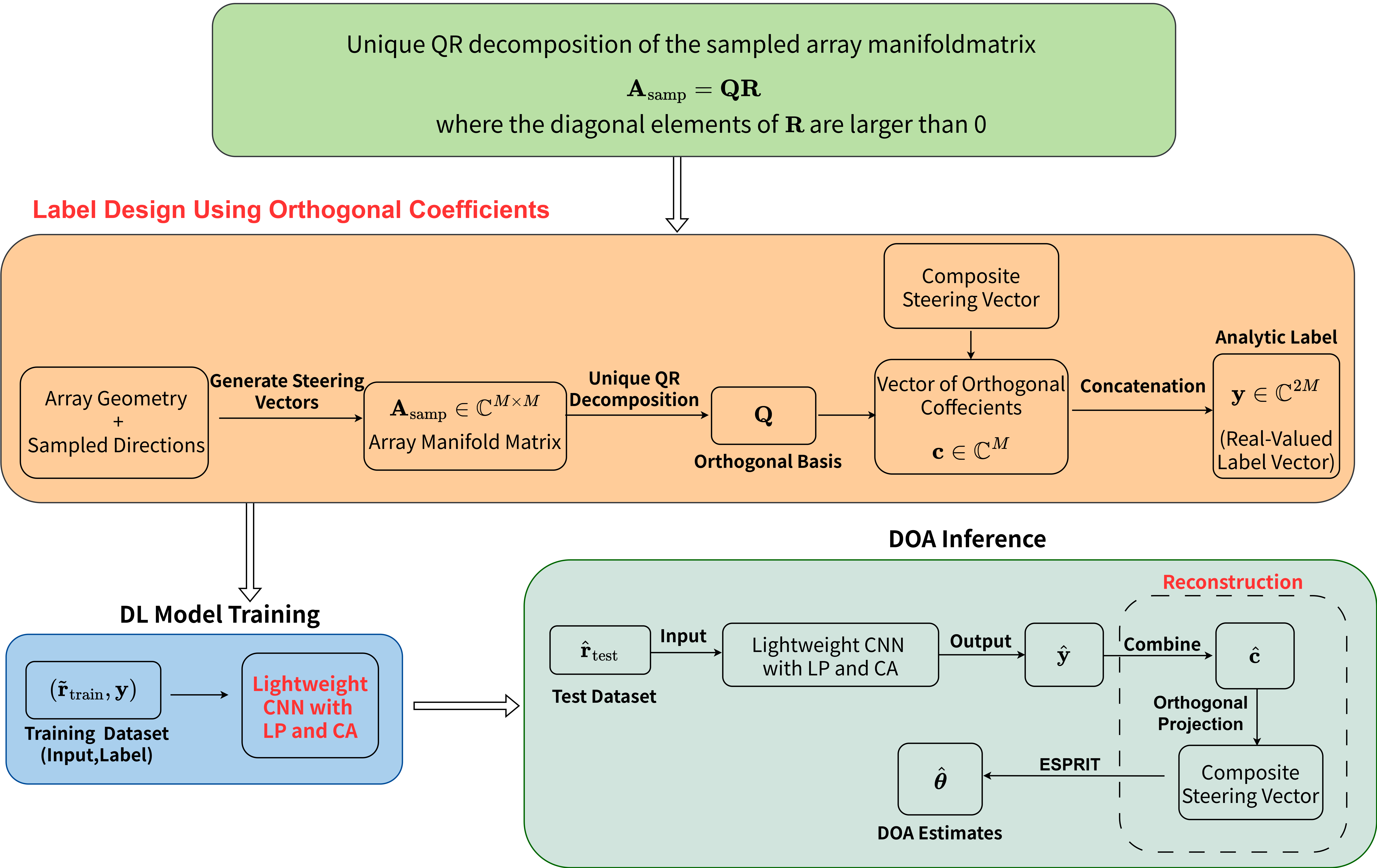}
    \caption{Overall view of OC-DOA. Here, DL, LP, and CA denote deep learning, linear projection, and channel attention, respectively. OC-DOA involves three novel modules, including new label design, a lightweight CNN with LP and CA, and the reconstruction of the composite steering vector.}
    \label{fig:label_design}
\end{figure*}

As illustrated in Fig.~\ref{fig:label_design}, in the training stage, we first construct the sampled array manifold matrix, of which the QR decomposition gives the orthogonal basis $\mathbf{Q}$. Then, we design the composite steering vector involving the DOAs and powers of sources. In a sequence, the projection of the composite steering vector to the orthogonal basis $\mathbf{Q}$ gives the vector of orthogonal coefficients.

The array covariance-based vector is utilized as the input feature, and the orthogonal coefficient vector is used as the supervision label.  During inference, the proposed predictor estimates the orthogonal coefficient vector, from which
the DOAs are subsequently recovered using the ESPRIT-based reconstruction
procedure described in Section~\ref{sec:theoretical basis}. The neural network of OC-DOA is specifically designed with a linear prediction (LP) layer to align the input feature with the orthogonal coefficient vector, and a channel-attention (CA) mechanism to adaptively weight the channel feature. The pipeline of the proposed OC-DOA is described as follows. 

The sample covariance matrix is first mapped to the orthogonal coefficient vector, from which the DOAs are subsequently recovered using the ESPRIT-based procedure. The main novelty lies in the construction of the canonical orthogonal coefficient vector and its usage as a structured supervision target for better generalization, enabling high-accuracy off-grid DOA estimation. In addition, a dedicated predictor architecture is developed to learn the covariance-to-coefficient mapping.

\subsection{Input Construction}

OC-DOA uses the covariance feature vector in Eq.(\ref{eq:input_vector})  to construct the input vector as follows. To facilitate real-valued neural network processing, the real and imaginary parts of the covariance vector are concatenated as:

\begin{equation}
\bar{\mathbf{r}}
=
\left[
\mathrm{Re}(\mathbf{r})^T,
\;
\mathrm{Im}(\mathbf{r})^T
\right]^T.
\end{equation}

The concatenated feature vector is subsequently normalized using the $L_2$ norm below.

\begin{equation}
\tilde{\mathbf{r}}
=
\frac{\bar{\mathbf{r}}}
{\|\bar{\mathbf{r}}\|_2}\in\mathbb{R}^{2L}.
\end{equation}

The normalized feature $\tilde{\mathbf{r}}$ finally serves as a one-channel input tensor.

\subsection{Orthogonal Coefficient Construction and Supervision}

Following the canonical orthogonal representation established in Section ~\ref{sec:theoretical basis}, the orthogonal basis matrix $\mathbf{Q}$ is utilized to construct the physics-driven supervision target for OC-DOA.
For each training sample, the steering vectors corresponding to the DOAs of sources are first constructed according to the array manifold. To account for unequal source powers, the steering vector of the DOA of each source is weighted by the square root of its source power. The resulting composite steering vector is expressed as:
\begin{equation}\label{eq:composited_steering}
\mathbf{S}_a
=
\sum_{k=1}^{K}
\sqrt{p_k}\,
\mathbf{a}(\theta_k),
\end{equation}
where $p_k$ denotes the power of the $k$-th source.

The composite steering vector is subsequently projected onto the canonical orthogonal basis to get the vector of orthogonal coefficients as follows.
\begin{equation}
\mathbf{c}
=
\mathbf{Q}^{H}\mathbf{S}_{a}
=
\sum_{k=1}^{K}\sqrt{p_k}\,
\boldsymbol{\beta}(\theta_k).
\label{eq:multisource_coefficient}
\end{equation}
where $\mathbf{c}\in\mathbb{C}^{M}$ denotes the orthogonal coefficient vector and $\boldsymbol{\beta}(\theta_k)=\mathbf{Q}^{H}\mathbf{a}(\theta_k)$ corresponding to Eq. (\ref{eq:single_direction_coefficient}). Since the basis matrix $\mathbf{Q}$ is uniquely determined by the canonical QR decomposition, the resulting coefficient vector is uniquely associated with the underlying steering vectors of the true DOAs, avoiding ambiguity in supervised label generation.

To facilitate the training of the real-valued network, the complex-valued coefficient vector is then converted into a real-valued supervision target by concatenating its real and imaginary components as follows.

\begin{equation}\label{eq:ctoy}
\mathbf{y}
=
\left[
\mathrm{Re}(\mathbf{c})^{T},
\;
\mathrm{Im}(\mathbf{c})^{T}
\right]^{T}.
\end{equation}

The resulting supervision target has dimension $D=2M$. Throughout this work, $M=16$, thus we have a 32-dimensional coefficient vector as the learning target. 

The network is trained by minimizing the mean squared error (MSE) ~\cite{Saxe2014,Day2025} between the predicted and ground-truth orthogonal coefficient vectors, defined as:
\begin{equation}
\mathcal{L}_{\mathrm{MSE}}
=
\frac{1}{D}
\left\|
\hat{\mathbf{y}}-\mathbf{y}
\right\|_2^2,
\end{equation}
where $\mathbf{y}\in\mathbb{R}^{D}$ and $\hat{\mathbf{y}}\in\mathbb{R}^{D}$ denote the ground-truth and predicted orthogonal coefficient vectors, respectively.

Compared with directly reconstructing grid-based spatial spectra, the proposed supervision strategy enables the predictor to learn a compact, physics-derived coefficient vector while avoiding the discretization error introduced by angular grids. The coefficient vector $\mathbf{y}$ therefore serves as the supervision target for learning the mapping from covariance-domain observations to canonical orthogonal coefficients.
\begin{figure*}[!t]
    \centering
\includegraphics[width=1\textwidth]{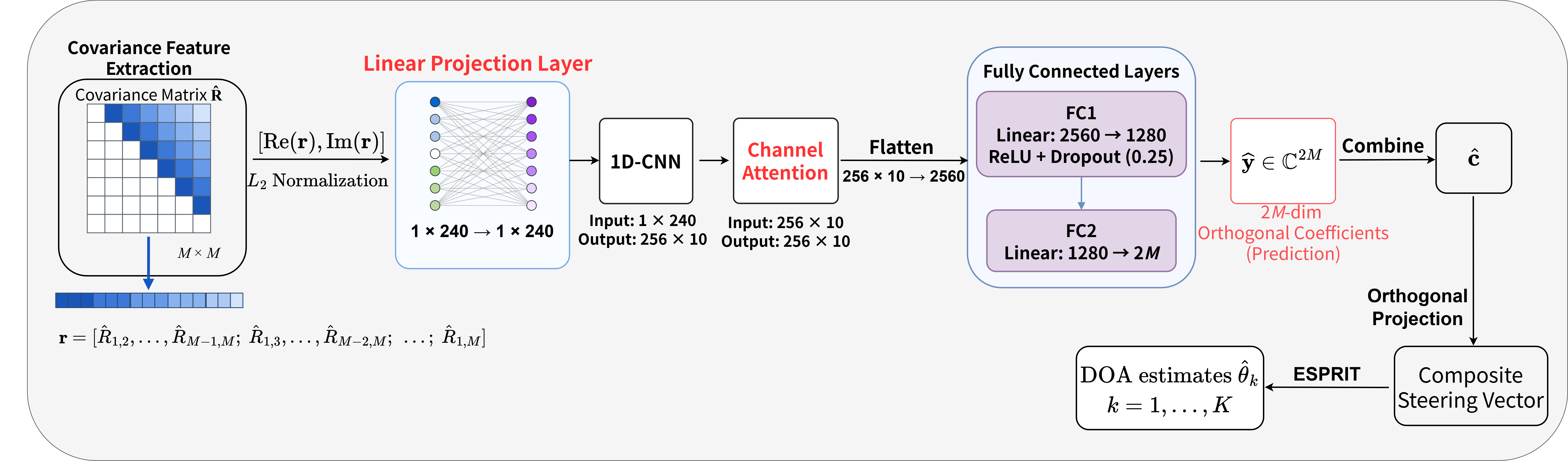}
    \caption{Detailed architecture of the proposed OC-DOA network.}
    \label{fig:ocdoa_structure}
\end{figure*}

\subsection{DL Architecture With LP and CA for Mapping From Covariance-Based Input to Orthogonal Coefficients}

The proposed OC-DOA is designed to learn the mapping from the covariance-based input feature to the canonical orthogonal coefficient target $\mathbf{y}$. As illustrated in Fig.~\ref{fig:ocdoa_structure}, the predictor consists of four functional stages: input transformation by the linear projection layer, coefficient feature extraction by 1D-CNN, feature refinement by channel attention, and orthogonal coefficient prediction by fully connected layers. These stages progressively transform covariance-domain observations into compact orthogonal coefficient predictions, which are subsequently used by ESPRIT for DOA estimation.

The first stage performs representation transformation through a linear projection layer (LP). Although the covariance-domain feature preserves the underlying DOA information, its representation differs substantially from that of the target orthogonal coefficients. Directly applying convolution to the original array covariance matrix-based representation, therefore, places a heavier burden on subsequent feature extraction. To reduce this representation mismatch, the LP performs a learnable global transformation that reorganizes covariance-domain features into a representation more suitable for orthogonal coefficient prediction. Linear projection operations have been widely adopted to improve feature transformation and representation adaptation in learning systems~\cite{Xue2024Projection}. In the proposed framework, however, the LP layer primarily serves as a representation alignment module that bridges the covariance-domain representation and the canonical orthogonal coefficient space, allowing the subsequent convolutional layers to focus on learning coefficient-related structural patterns.

After representation alignment of the LP layer, a compact one-dimensional CNN (1D-CNN) module is employed to extract local structural features from the transformed
representation. This module is tailored to the proposed orthogonal coefficient
supervision framework.
Specifically, compact channel widths of the convolutional layers are adopted to match the $2M$-dimensional  
coefficient vector while maintaining a lightweight network structure. The detailed hyperparameters of the 1D-CNN module are summarized in
Table~\ref{tab:1dcnn_architecture}.

\begin{table}[!b]
\centering
\caption{Hyperparameters of 1D-CNN module}
\label{tab:1dcnn_architecture}

\small
\setlength{\tabcolsep}{2.4pt}
\renewcommand{\arraystretch}{1.05}

\begin{tabular}{lccccc}
\hline
\textbf{Hyperparameters} &
\textbf{Layer 1} &
\textbf{Layer 2} &
\textbf{Layer 3} &
\textbf{Layer 4} &
\textbf{Layer 5} \\
\hline
Kernel size     & 5  & 5  & 5   & 5   & 3   \\
Stride          & 1  & 2  & 2   & 2   & 1   \\
Padding         & 2  & 2  & 0   & 0   & 0   \\
Input channels  & 2  & 64 & 64  & 128 & 128 \\
Output channels & 64 & 64 & 128 & 128 & 256 \\
\hline
\end{tabular}
\end{table}

To further improve feature discrimination, a channel attention module (CA) is introduced afterwards. The CA mechanism adaptively weights channel-wise feature responses by modeling the dependencies among feature channels~\cite{Hu2018}. Since different feature channels contribute unequally to orthogonal coefficient prediction, the attention mechanism learns adaptive channel-wise weights to emphasize informative responses while suppressing less relevant feature channels. By applying attention to the features extracted by the convolutional backbone, the proposed architecture enhances feature discrimination with only a marginal increase in computational cost.

Finally, the refined feature representation is flattened and mapped to the predicted orthogonal coefficient vector $\hat{\mathbf{c}}$ through two fully connected layers. During inference, the predicted orthogonal coefficient vector $\hat{\mathbf{c}}$ is re-projected back as the composite steering vector, which is decoded into the final DOA estimates $\{\hat{\theta}_{k}\}_{k=1}^{K}$ using an ESPRIT-based estimator~\cite{Roy1989}.

\subsection{Reconstruction of the composite steering vector}
\label{subsec:esprit_recovery}
After obtaining the real-valued output $\hat{\mathbf{y}}$ from the OC-DOA network, an ESPRIT-based analytical recovery procedure is employed to estimate the source directions. 

In particular, the outputted vector $\hat{\mathbf{y}}$ is first converted into the estimated complex-valued orthogonal coefficient vector $\hat{\mathbf{c}}$ as shown in Eq.(\ref{eq:reconstruced_c}), where $\hat{\mathbf{y}}_{1:M}$ and 
$\hat{\mathbf{y}}_{M+1:2M}$ are the vectors formed by the first $M$ elements and the last $M$ elements of the vector $\hat{\mathbf{y}}$. Note that Eq. (\ref{eq:reconstruced_c}) is the inverse operation to Eq. (\ref{eq:ctoy}). Then, the estimated orthogonal coefficient vector is mapped back through the canonical orthogonal basis to reconstruct the composite steering vector $\hat{\mathbf{S}}_{a}$, as given in Eq.(\ref{eq:estimated_SQ}), which is the inverse operation to Eq. (\ref{eq:multisource_coefficient}).

\begin{equation}\label{eq:reconstruced_c}
\hat{\mathbf{c}}
=
\hat{\mathbf{y}}_{1:M}
+
j\,\hat{\mathbf{y}}_{M+1:2M}.
\end{equation}
\begin{equation} \label{eq:estimated_SQ}
\hat{\mathbf{S}}_{a}
=
\mathbf{Q}\hat{\mathbf{c}}.
\end{equation}

Note that the vector $\hat{\mathbf{S}}_{a}$ retains the spatial structure associated with the source steering vectors, which is therefore used by the ESPRIT for recovering DOAs of sources below.

\subsection{ESPRIT for Estimating the DOAs based on the reconstructed composite steering vector}
 
For a uniform linear array (ULA), in order to expose the spatial shift-invariance structure contained in the reconstructed
vector $\hat{\mathbf{S}}_{a}$, $\widehat{\mathbf{S}}_{a}$ is rearranged into a Hankel
data matrix $\mathbf{Y}$ in Eq.(\ref{eq:Hankel}). The parameter $\tilde{L}$ and the number of columns $N_c$
are determined according to Eq. (\ref{eq:hankel_parameter}). As shown in Eq.(\ref{eq:Hankel}), each row of
$\mathbf{Y}$ contains a length-$N_c$ segment of
$\widehat{\mathbf{S}}_{a}$, while the starting index is shifted by one element between adjacent rows. Afterwards, the SVD is applied to the matrix $\mathbf{Y}$ to extract the $K$-dimensional signal subspace. In sequence, the standard ESPRIT procedure is applied to estimate the DOAs~\cite{Roy1989,ESPRIT_conf}.

\begin{equation}\label{eq:hankel_parameter}
\tilde{L}
=
\max\left(
\left\lfloor\frac{M}{2}\right\rfloor,\,
K+1
\right),
\qquad
N_c=M-\tilde{L}+1.
\tag{33}
\end{equation}

\begin{equation}\label{eq:Hankel}
\mathbf{Y}
=
\begin{bmatrix}
\widehat{S}_{a}(1) &
\widehat{S}_{a}(2) &
\cdots &
\widehat{S}_{a}(N_c)
\\
\widehat{S}_{a}(2) &
\widehat{S}_{a}(3) &
\cdots &
\widehat{S}_{a}(N_c+1)
\\
\vdots &
\vdots &
\ddots &
\vdots
\\
\widehat{S}_{a}(\tilde{L}) &
\widehat{S}_{a}(\tilde{L}+1) &
\cdots &
\widehat{S}_{a}(M)
\end{bmatrix}
\in
\mathbb{C}^{\tilde{L}\times N_c}.
\tag{34}
\end{equation}

\section{Simulations}
\label{sec:simulation_results}

This section evaluates the proposed OC-DOA through a series of simulation experiments. The training data generation procedure and ablation study are first presented, followed by the common simulation configuration. The DOA estimation performance is then evaluated under various testing conditions in the two-source scenario, including SNR, number of snapshots, DOA separation, source power ratio, and phase error. The evaluation is further extended to three- and four-source scenarios to examine the scalability of the proposed OC-DOA network trained on a 2-source scenario. Finally, the computational performance, observed performance trends, and limitations of the evaluated methods are discussed.

\subsection{Training Data Generation}
\label{subsec:data_generation}

\begin{table}[htbp]
\centering
\caption{Experimental settings for training data generation}
\label{tab:experimental_settings}

\renewcommand{\arraystretch}{1.18}
\footnotesize

\begin{tabular}{ll}
\hline
\textbf{Item} & \textbf{Setting} \\
\hline
Array & ULA, $M=16$ \\
source number & $K=2$ \\
DOA range & $[-60^\circ,60^\circ]$ \\
DOA grid & $1^\circ$ \\
SNR & $\{-12,-10,-5,0,5\}$ dB \\
Noise realizations & 10 per configuration \\
Source power ratio & $\{1.1,1.2,1.3,\cdots, 2.0\}$ \\
Optimizer & Adam ($\beta_1=0.9$, $\beta_2=0.999$) \\
Batch size & 32 \\
Learning rate & 0.001 \\
Training epochs & 100 \\
\hline
\end{tabular}

\end{table}
To ensure a fair comparison, all DL-based methods are trained and evaluated using the same data generation procedure. As summarized in Table~\ref{tab:experimental_settings}, for the training data, we consider 2 sources. The training dataset is constructed by enumerating pairwise combinations of source directions over the $121$ uniformly spaced angular grid points in $[-60^\circ,60^\circ]$ with $1^\circ$ grid size, obtaining all valid two-source configurations, resulting in the number of angle pairs equal to $\mathrm{C}_{121}^{2}$~\cite{Data_exploration2026}. For each angle pair and five SNR levels in \{$-12$, $-10$, $-5$, $0$, $5$\}dB, ten independent noise realizations are generated per configuration to improve statistical robustness. Additionally, 10 source power ratios from $1.1$ to $2.0$ with a step size of $0.1$ are included to cover unequal-power scenarios. In total, the training dataset comprises
\begin{equation}
\mathrm{C}_{121}^{2} \times 5 \times 10 \times 10 = 3630000
\end{equation} samples, which is split into $80\%$ for training and $20\%$ for validation using stratified random sampling.
The source signals and noises are generated as complex Gaussian random sequences over $N$ snapshots. For each sample, the array covariance matrix is estimated from the received array signals, and the covariance-based input features are extracted following the procedure described in Section \ref{sec:method}. The supervision label is a concatenated version of the real and imaginary parts of the orthogonal coefficients, which are generated by the projection of the composite steering vectors of the true DOAs to the unique orthogonal basis matrix $\mathbf{Q}$, according to Eqs. (\ref{eq:composited_steering}) and (\ref{eq:multisource_coefficient}).

\subsection{Ablation Study}
\label{subsec:ablation}

This section evaluates the contributions of two components in OC-DOA: the Linear Projection Layer (LP) and the channel attention (CA) module. The LP maps the covariance-domain input into a feature space suitable for orthogonal coefficient regression, whereas the CA module adaptively weights the extracted channel responses. Four configurations are evaluated: the complete OC-DOA predictor, OC-DOA without LP, OC-DOA without CA, and OC-DOA without both components, as summarized in Table~\ref{tab:ablation_variants}.

\begin{table}[!t]
\centering
\caption{Configuration of the Four Ablation Model Variants}
\label{tab:ablation_variants}
\renewcommand{\arraystretch}{1.1}
\begin{tabular}{c c c}
\hline
\bfseries Variant & \bfseries LP & \bfseries CA \\
\hline
OC-DOA & $\checkmark$ & $\checkmark$ \\
w/o CA & $\checkmark$ & $\times$ \\
w/o LP & $\times$ & $\checkmark$ \\
w/o LP \& CA & $\times$ & $\times$ \\
\hline
\end{tabular}
\end{table}

All ablation models are trained using the same settings in Table~\ref{tab:experimental_settings}. 

Since all variants are trained using the same orthogonal coefficient supervision strategy, their prediction capability is evaluated directly by the performance of the coefficient estimates, which is measured using the root mean square error (RMSE), denoted as $RMSE_c$ in Eq. (\ref{eq:RMSEc}). 

\begin{equation}\label{eq:RMSEc}
RMSE_c
=
\sqrt{
\frac{1}{M_cM_sD}
\sum_{i=1}^{M_c}
\sum_{j=1}^{M_s}
\left\|
\hat{\mathbf{y}}_{i,j}
-
\mathbf{y}_{i,j}
\right\|_2^2
},
\end{equation}
where $\mathbf{y}_{i,j}$ and $\hat{\mathbf{y}}_{i,j}$ denote the ground-truth and predicted real-valued orthogonal coefficient vectors, respectively, for the $i$-th MC trail and $j$-th sample. $D=2M$ denotes their dimension. $M_c$ is the number of Monte Carlo trials. $M_s$ is the number of angle combinations generated for each trial as follows. Note that the source angles are drawn randomly from $[-60^{\circ}, 60^{\circ}]$ with a constraint that all source angles are distinct.

\begin{figure}[t]
\centering
\includegraphics[width=0.95\linewidth]{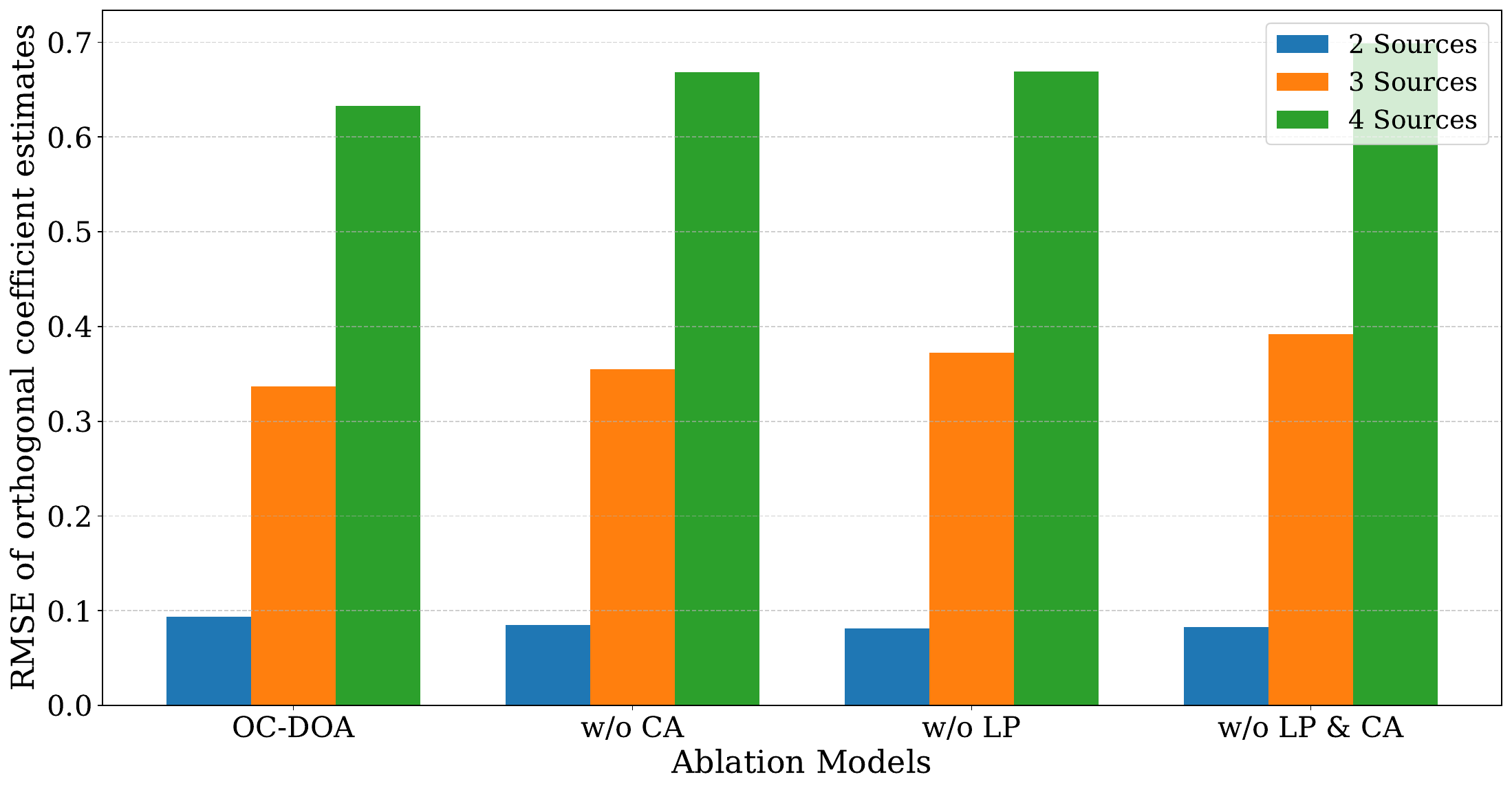}
\caption{RMSE of coefficient estimates by different OC-DOA variants under two-, three-, and four-source scenarios.}
\label{fig:ablation_bar}
\end{figure}

The comparison is conducted under $\mathrm{SNR}=-10$~dB, $N=400$ snapshots, $M_c=100$, and $M_s=30$, considering two-, three-, and four-source scenarios. For each source-number configuration, the test samples are randomly generated under the same simulation conditions, and a fixed random seed is used to ensure a consistent evaluation dataset across all ablation models. The result is given in  Fig.~\ref{fig:ablation_bar}, 

Fig.~\ref{fig:ablation_bar} illustrates the coefficient regression performance of the four variants under different source numbers. As the number of sources increases, the coefficient prediction task becomes more challenging due to the increased superposition complexity of multiple steering vectors. Nevertheless, the complete OC-DOA consistently achieves the lowest error of the coefficient estimates across different source numbers.

The ablation results demonstrate the complementary effects of LP and CA. Removing LP leads to increased coefficient estimation errors, indicating that representation alignment between covariance-domain features and the orthogonal coefficient target is essential for effective regression. Meanwhile, removing CA also degrades performance, confirming that adaptive feature weighting further improves discriminative feature extraction. Therefore, the complete OC-DOA predictor with both LP and CA is adopted in the subsequent simulation experiments.
\subsection{Simulation Configuration}
\label{subsec:simulation_setup}
During testing, the DOAs are set to off-grid values, such as
$-34.64^\circ$ and $-8.31^\circ$, which are not included in the training dataset as the angular grid size is $1^\circ$ for training data generation. New random source signals and noise
realizations are generated for each Monte Carlo trial. Therefore, the
test samples are different from the training data, and the evaluation
reflects the generalization ability of the proposed method rather than
memorization of training configurations.
The common array configuration, compared methods, training settings, and evaluation metric used throughout this chapter are summarized in Table~\ref{tab:params}. Unless otherwise specified, only the investigated variable is changed in each experiment, while the remaining settings follow Table~\ref{tab:params}.
\begin{table}[t]
\centering
\caption{General simulation parameters}
\label{tab:params}

\renewcommand{\arraystretch}{1.18}
\footnotesize

\begin{tabular}{@{}p{0.38\linewidth}p{0.57\linewidth}@{}}
\hline
\textbf{Parameter} & \textbf{Setting} \\
\hline
Array geometry & Uniform linear array (ULA) \\
Number of sensors & $M=16$ \\
Inter-element spacing & $d=\lambda/2$ \\
Angular sector & $[-60^\circ,60^\circ]$ \\
Default sources & $K=2$ (multi-source: $K=3,4$) \\
Compared methods & OC-DOA, CNN~\cite{Papageorgiou2021}, HMC-ViT~\cite{Xie2025HMCViT}, MUSIC, and CBF \\
Theoretical reference & Cramér--Rao bound (CRB) \\
Grid resolution & DL methods: $1^\circ$; MUSIC/CBF: $1^\circ$ and $0.1^\circ$ \\
Evaluation metric & RMSE, 100 Monte Carlo trials \\
Testing data & Off-grid DOAs, new noise realizations \\
\hline
\end{tabular}

\end{table}

The RMSE is used as the main quantitative metric for evaluating DOA estimation accuracy, which is defined as
\begin{equation}
\mathrm{RMSE}
=
\sqrt{
\frac{1}{M_c K}
\sum_{i=1}^{M_c}
\sum_{k=1}^{K}
\left(\hat{\theta}_{k,i}-\theta_k\right)^2
},
\label{eq:rmse}
\end{equation}
where $M_c$ denotes the number of Monte Carlo trials, $K$ denotes the number of sources, $\theta_k$ represents the true DOA of the $k$-th source, and $\hat{\theta}_{k,i}$ represents the estimated DOA of the $k$-th source in the $i$-th Monte Carlo trial. A smaller RMSE indicates higher DOA estimation accuracy.
\subsection{Simulation Results for Two Sources}
\label{subsec:rmse_comparison}

Based on the RMSE metric defined above, five groups of comparative experiments are conducted under the two-source scenario. The SNR is first varied to examine the noise robustness of OC-DOA. The number of snapshots is then varied to evaluate its performance under limited-snapshot conditions. The effects of DOA separation and source power ratio are further investigated to assess the resolution capability and robustness to source power imbalance, respectively. Finally, phase errors are introduced to examine the robustness of OC-DOA to array imperfections. Unless otherwise specified, the remaining settings follow Table~\ref{tab:params}. 

\subsubsection{RMSE Versus SNR}

\begin{figure}[!t]
\centering
\includegraphics[width=0.95\linewidth]{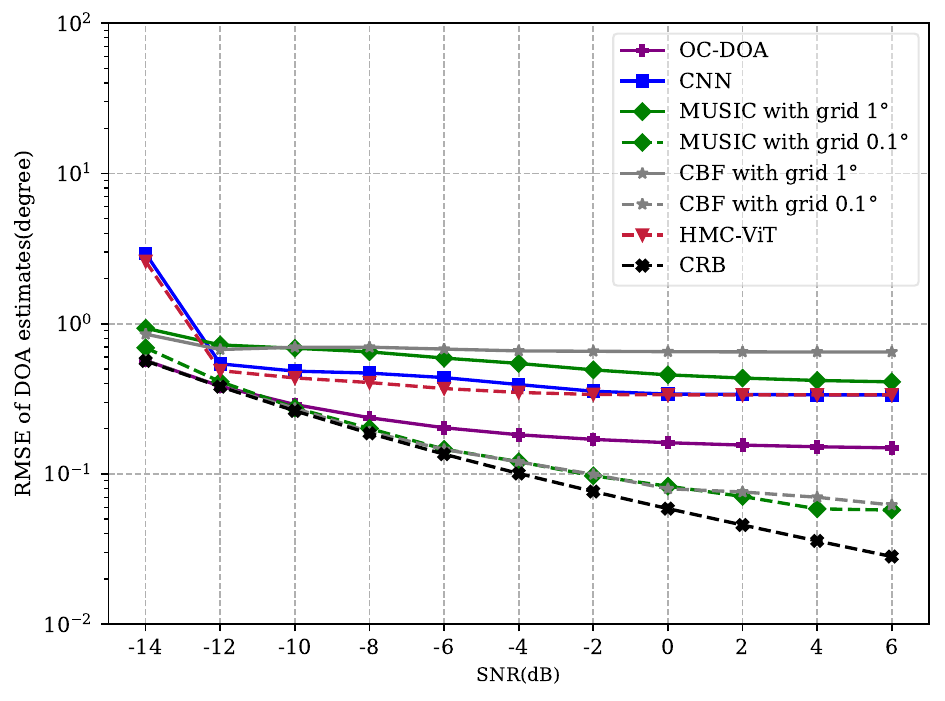}
\caption{RMSE of DOA estimates versus SNR.}
\label{fig:snr}
\end{figure}
In this experiment, the SNR is varied to evaluate the noise robustness of different methods, while the remaining settings follow Table~\ref{tab:params}. The DOAs of the two sources are fixed at
$\theta_1=-34.64^\circ$ and $\theta_2=-8.31^\circ$, while the number of snapshots is set to $N=400$. The source power ratio is fixed at 1. The SNR varies from $-14$ dB to $6$ dB with an interval of $2$ dB. For each SNR value, the RMSE is calculated over 100 Monte Carlo trials. The RMSE results of different methods under various SNR conditions are shown in Fig.~\ref{fig:snr}.

From Fig.~\ref{fig:snr}, it can be observed that the RMSEs of most methods reduce as the SNR increases, since the influence of noise on covariance estimation is gradually reduced. Among all DL-based
methods, OC-DOA consistently achieves the lowest RMSE over the entire tested SNR range. In particular, under low-SNR conditions, OC-DOA consistently outperforms CNN and HMC-ViT, indicating that the proposed orthogonal-coefficient regression framework can effectively extract DOA-related information even when the received signals are severely contaminated by noise in low SNRs.

Compared with the traditional methods, OC-DOA consistently achieves
lower RMSE than MUSIC and CBF with a $1^\circ$ grid throughout the tested SNR range. Moreover, under low-SNR conditions, OC-DOA remains close to the CRB lower bound and achieves comparable performance to MUSIC and CBF with a $0.1^\circ$ grid. The fine-grid MUSIC and CBF methods benefit more significantly from increasing SNR and achieve lower RMSE than OC-DOA only in the relatively high-SNR region. These results indicate that OC-DOA can maintain high estimation accuracy without relying on a fine angular search and has a clear advantage under low-SNR conditions.

\subsubsection{RMSE Versus number of snapshots}

\begin{figure}[!t]
\centering
\includegraphics[width=0.95\linewidth]{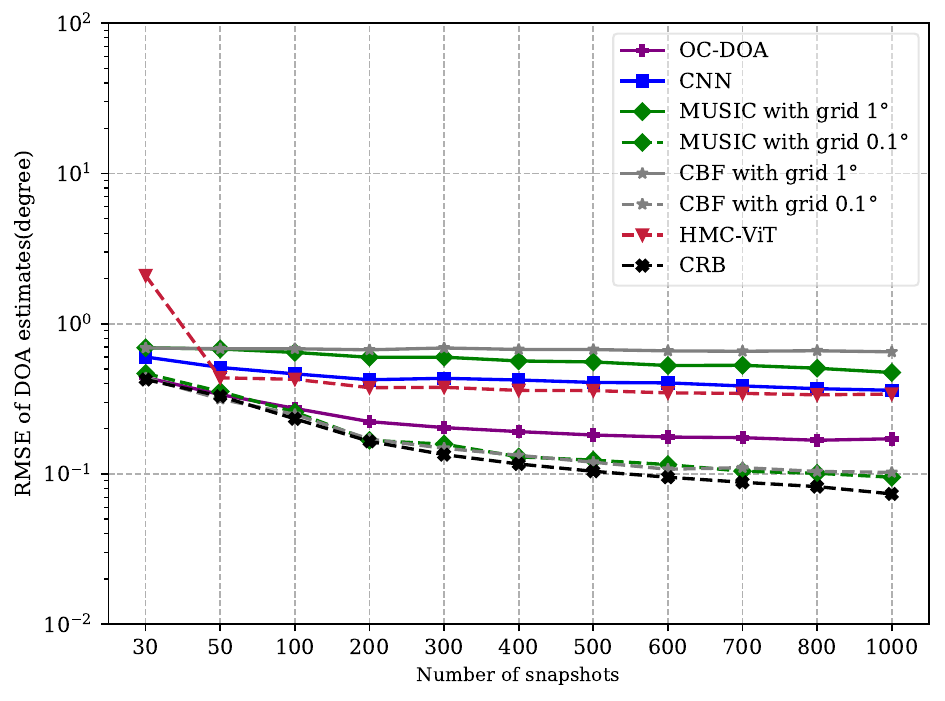}
\caption{RMSE of DOA estimates versus number of snapshots.}
\label{fig:snapshots}
\end{figure}
In this experiment, the number of snapshots is varied to evaluate the
performance of different methods under limited snapshot conditions.
The SNR is fixed at $-5$ dB, and the DOAs of the two sources are
fixed at $\theta_1=-34.64^\circ$ and $\theta_2=-8.31^\circ$, respectively. The
source power ratio is fixed at 1. The number of snapshots is selected from 
$\{30,50,100,200,300,400,500,600,700,800,1000\}$. For each snapshot number, the RMSE is calculated over 100 Monte Carlo trials. 

As shown in Fig.~\ref{fig:snapshots}, the RMSE of most methods generally decrease as the number of snapshots increases, since more snapshots provide more reliable statistical information for covariance estimation. Among all DL-based methods, OC-DOA consistently achieves the lowest RMSE over the entire tested snapshot range. In particular, even when only 30 or 50 snapshots are available, OC-DOA maintains a relatively small estimation error and outperforms CNN and HMC-ViT. This indicates that the proposed orthogonal coefficient supervision framework is less dependent on large sample support and can effectively recover DOA information under
limited snapshot conditions.
The 
Compared with the traditional methods, OC-DOA consistently achieves lower RMSE than MUSIC and CBF with a $1^\circ$ grid throughout the tested snapshot range. Moreover, under limited snapshot conditions, OC-DOA remains close to the CRB lower bound and achieves comparable performance to MUSIC and CBF with a $0.1^\circ$ grid. As the number of snapshots
increases, more reliable covariance estimates enable the fine-grid MUSIC and CBF methods to achieve lower RMSE. Consequently, they achieve lower RMSE than OC-DOA when a relatively large number of snapshots is
available.

\subsubsection{RMSE Versus DOA separation}
\begin{figure}[!htbp]
\centering
\includegraphics[width=0.95\linewidth]{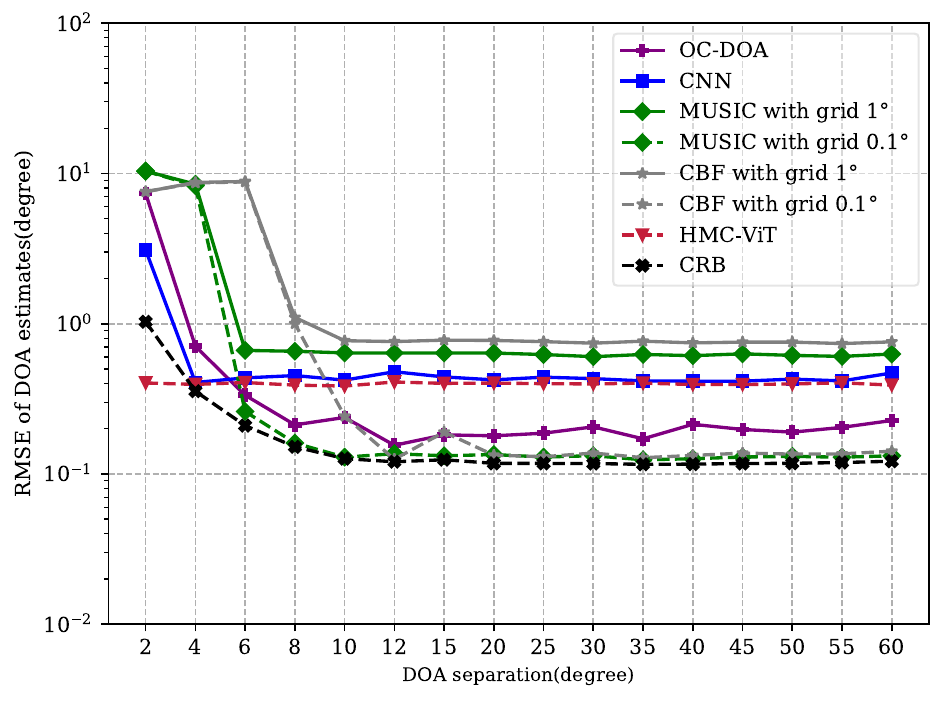}
\caption{RMSE of DOA estimates versus DOA separation.}
\label{fig:doa_separation}
\end{figure}

In this experiment, the DOA of the first
source is fixed at $\theta_1=-34.64^\circ$,
while that of the second source is set as
$\theta_2=\theta_1+\Delta\theta$. The SNR and the
number of snapshots are fixed at $-5$ dB and
$N=400$, respectively. The source power ratio is fixed at 1. The DOA separation
$\Delta\theta$ is selected from
$\{2^\circ,\allowbreak 4^\circ,\allowbreak
6^\circ,\allowbreak
8^\circ,\allowbreak 10^\circ,\allowbreak
12^\circ,\allowbreak
15^\circ,\allowbreak 20^\circ,\allowbreak
25^\circ,\allowbreak
30^\circ,\allowbreak
35^\circ,\allowbreak 40^\circ,\allowbreak
45^\circ,\allowbreak
50^\circ,\allowbreak 55^\circ,\allowbreak
60^\circ\}$. For each DOA separation, the RMSE
is calculated over 100 Monte Carlo trials. The RMSEs versus DOA separation are given in
Fig.~\ref{fig:doa_separation}.

From Fig.~\ref{fig:doa_separation}, the
estimation accuracy of most
methods deteriorates when the two sources are
closely spaced. Among the DL-based methods, OC-DOA achieves the best performance at DOA separations of $6^\circ$ and above, clearly outperforming CNN and HMC-ViT. Except for the challenging $2^\circ$ and $4^\circ$ cases, OC-DOA maintains a relatively low and stable RMSE as the DOA separation increases.

Compared with the traditional methods, OC-DOA achieves lower RMSE than MUSIC and CBF with a $1^\circ$ grid under most tested conditions.
Overall, although the fine-grid MUSIC and CBF
methods achieve lower RMSE over much of the
experimental range, OC-DOA maintains a
relatively low and stable RMSE and remains close
to the CRB lower bound, demonstrating strong
resolution capability and stable estimation
performance.

\subsubsection{RMSE versus power ratio}

\begin{figure}[t]
\centering
\includegraphics[width=0.95\linewidth]{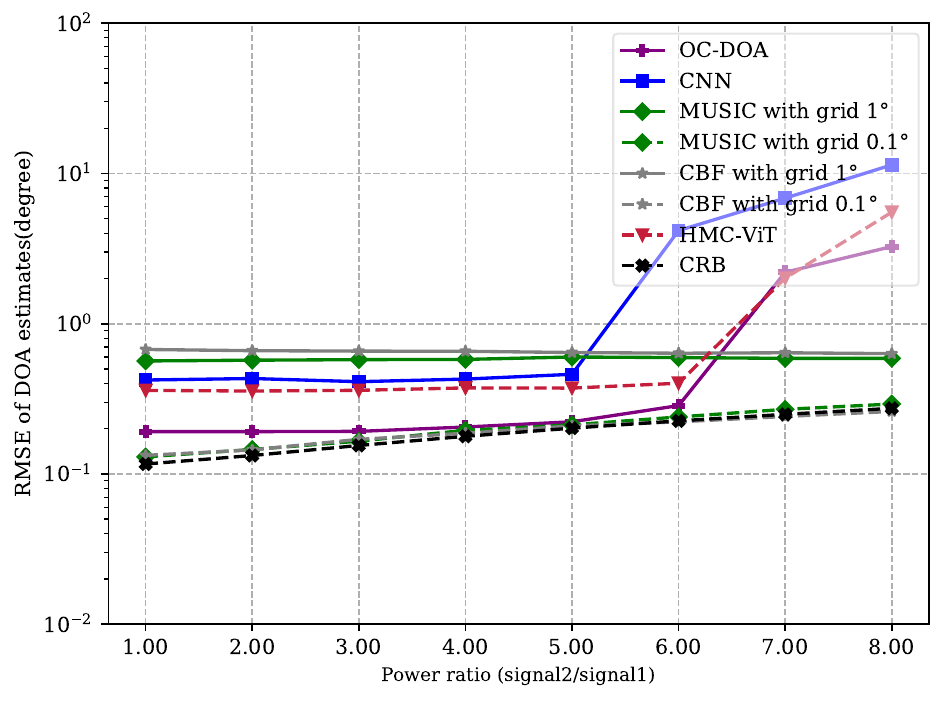}
\caption{RMSE of DOA estimates versus power ratio.}
\label{fig:power_ratio}
\end{figure}

In this experiment, the source power ratio is varied to evaluate the
robustness of different methods under unequal-power conditions. The
DOAs of the two sources are fixed at $\theta_1=-34.64^\circ$ and
$\theta_2=-8.31^\circ$, while the SNR and the number of snapshots are fixed at $-5$ dB and $N=400$, respectively. The source power ratio, defined as the power of the second source divided by that of the first source, varies from 1.0 to 8.0 with an interval of 1.0. For each power-ratio setting, the RMSE is calculated over 100 Monte Carlo trials. 

As shown in Fig.~\ref{fig:power_ratio}, the DL-based methods exhibit different degrees of performance degradation as the source power ratio increases. Among the DL-based methods, OC-DOA achieves the lowest RMSE over the tested range and is less sensitive to increasing source power imbalance than CNN and HMC-ViT. In particular, CNN begins to exhibit noticeable performance degradation at a power ratio of 5, whereas the degradation of HMC-ViT and OC-DOA becomes more pronounced at a power ratio of 6. Nevertheless, OC-DOA exhibits a slower degradation trend as the power ratio further increases.

Compared with the conventional methods, OC-DOA remains relatively close to the CRB under low power-ratio conditions and achieves comparable performance to MUSIC and CBF with a $0.1^\circ$ grid. At a power ratio of 6, the performance of OC-DOA begins to deteriorate, whereas the conventional methods show substantially smaller variations under source power imbalance.

It is worth noting that the maximum source power ratio in the training data is 2. As shown in Fig.~\ref{fig:power_ratio}, the DL-based methods retain a certain degree of generalization to test cases with power ratios beyond the training range. However, for significantly imbalanced sources, such as a power ratio of 7, the performance of the DL-based methods degrades substantially. This limitation could be alleviated by extending the training data to cover a wider range of source power ratios.

\subsubsection{RMSE versus phase error}

In practice, phase errors are unavoidable in practice due to manufacturing tolerances and trace length discrepancies across the RF front-end channels of the sensor array. Furthermore, dynamic operational factors, such as thermal drift and component aging, continuously perturb the phase responses of individual array elements over time. Therefore, in this experiment, the phase error is varied to evaluate the
robustness of different methods under array phase imperfections. 

\begin{equation}
\mathbf{x}(t) = \boldsymbol{\Gamma}(\boldsymbol{\phi}) \mathbf{A}(\boldsymbol{\theta}) \mathbf{s}(t) + \mathbf{n}(t),
\end{equation}
Noted that $\boldsymbol{\Gamma}(\boldsymbol{\phi}) \in \mathbb{C}^{M \times M}$ is the phase error matrix, and it is a diagonal matrix, defined as:

\begin{equation}
\boldsymbol{\Gamma}(\boldsymbol{\phi}) = \operatorname{diag}\left(e^{j\phi_1}, e^{j\phi_2}, \dots, e^{j\phi_M}\right),
\end{equation}
where $\boldsymbol{\phi} = [\phi_1, \phi_2, \dots, \phi_M]^T$ is the vector of phase errors for each array element. Each phase error is modeled as an independent zero-mean uniform random variable, i.e., $\phi_m \sim \mathcal{U}(-\Delta, \Delta)$, where $\Delta$ denotes the maximum phase perturbation. Consequently, the standard variance $\sigma_\phi$ is given by:
\begin{equation}
\sigma_\phi = \frac{\Delta}{\sqrt{3}}, \quad \forall m \in \{1, 2, \dots, M\}.
\end{equation}

\begin{figure}[t]
\centering
\includegraphics[width=0.95\linewidth]{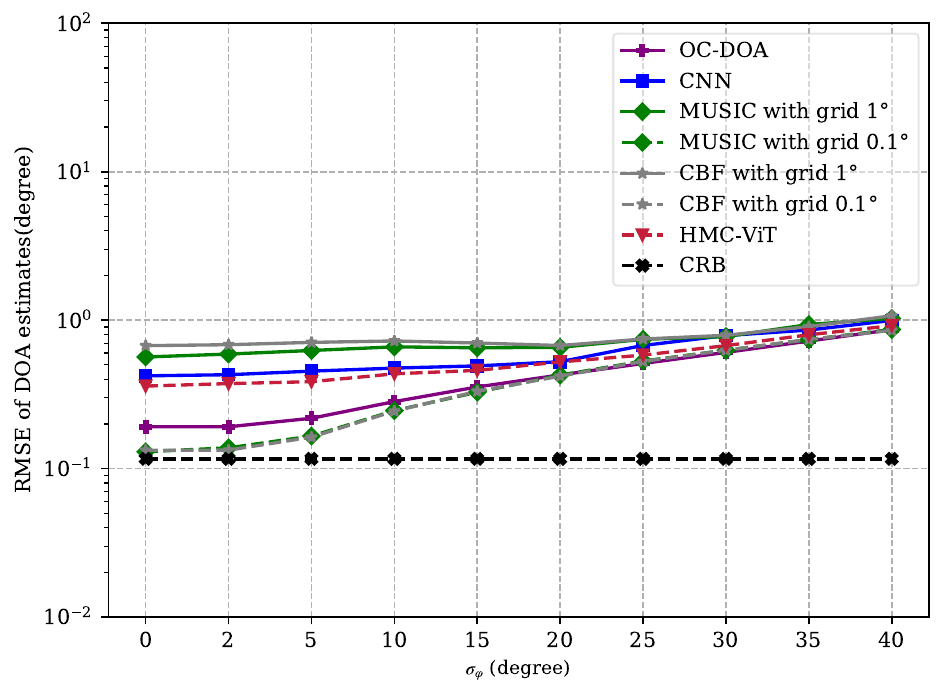}
\caption{RMSE of DOA estimates versus standard variance of phase error.}
\label{fig:phase_error}
\end{figure}

The DOAs of the two sources are fixed at
$\theta_1=-34.64^\circ$ and $\theta_2=-8.31^\circ$, while the SNR
and the number of snapshots is fixed at $-5$ dB and $N=400$,
respectively. The source power ratio is fixed at 1. The standard covariance $\sigma_\phi$ of the phase
error is selected from
$\{
0^\circ,2^\circ,5^\circ,10^\circ,15^\circ,20^\circ,
25^\circ,30^\circ,35^\circ,40^\circ\}$.
For each phase-error setting, the RMSE is calculated over 100 Monte
Carlo trials. The results are shown in
Fig.~\ref{fig:phase_error}.

From Fig.~\ref{fig:phase_error}, the estimation
accuracy of all methods deteriorates as the phase error
increases, and their RMSEs gradually converge
as the phase error becomes large. Among the
DL-based methods, OC-DOA achieves the best
performance under relatively low phase-error
conditions and clearly outperforms CNN and
HMC-ViT. As the phase error increases, the
RMSEs of all DL-based methods increase.

Compared with the traditional methods, OC-DOA
achieves comparable performance to MUSIC and CBF
with a $0.1^\circ$ grid over most of the tested
phase-error range, while clearly outperforming MUSIC
and CBF with a $1^\circ$ grid under low phase-error
conditions. OC-DOA also remains close to the CRB
lower bound under small phase errors, demonstrating
strong robustness to array phase imperfections and
stable estimation performance.

Overall, the above results demonstrate that OC-DOA provides accurate and stable DOA estimation under different testing conditions. Compared with the other DL-based methods, OC-DOA generally achieves lower RMSE under variations in SNR, number of snapshots, DOA separation, source power ratio, and phase error. It also remains competitive with the traditional methods across the tested conditions and remains close to the CRB lower bound in several experiments. These results verify the robustness of OC-DOA against noise, limited snapshots, closely spaced sources, unequal source powers, and array phase errors.

\subsection{Simulation Results for Multiple Sources}
\label{subsec:multi_source}
Recall that the OC-DOA network is trained in the 2-source scenario. We further evaluate the scalability of the trained OC-DOA under multi-source scenarios.
Here, the number
of sources is increased to $K=3$ and $K=4$,
while the remaining
common settings follow Table~\ref{tab:params}
unless otherwise
specified. For the three-source case, the DOAs
are set to
$\theta_1=-34.64^\circ$, $\theta_2=-8.31^\circ$,
and
$\theta_3=12.45^\circ$. For the four-source
case, the DOAs are set to
$\theta_1=-34.64^\circ$, $\theta_2=-8.31^\circ$,
$\theta_3=12.45^\circ$, and
$\theta_4=28.57^\circ$.

When varying the SNR, the number of snapshots is fixed at $N=400$. When varying the number of snapshots, the SNR is fixed at $-5$ dB. For each testing condition, the RMSE is calculated over 100 Monte Carlo trials.
\begin{figure}[!t]
    \centering

    \begin{minipage}{\linewidth}
        \centering
        \includegraphics[width=0.95\linewidth]{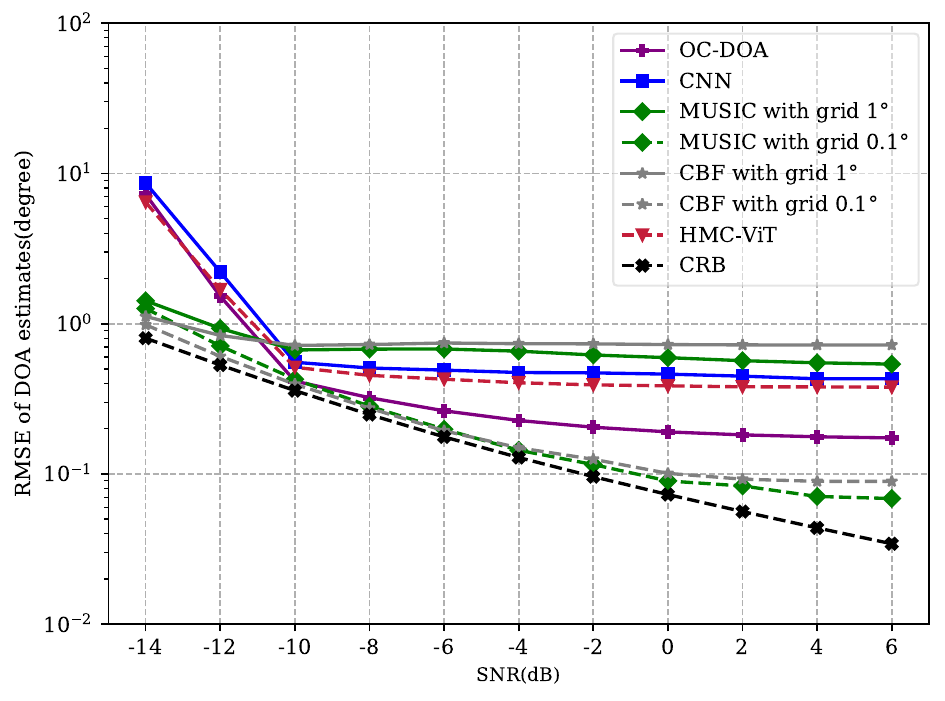}
        
        \vspace{-1mm}
        (a)
    \end{minipage}

    \vspace{2mm}

    \begin{minipage}{\linewidth}
        \centering
       \includegraphics[width=0.95\linewidth]{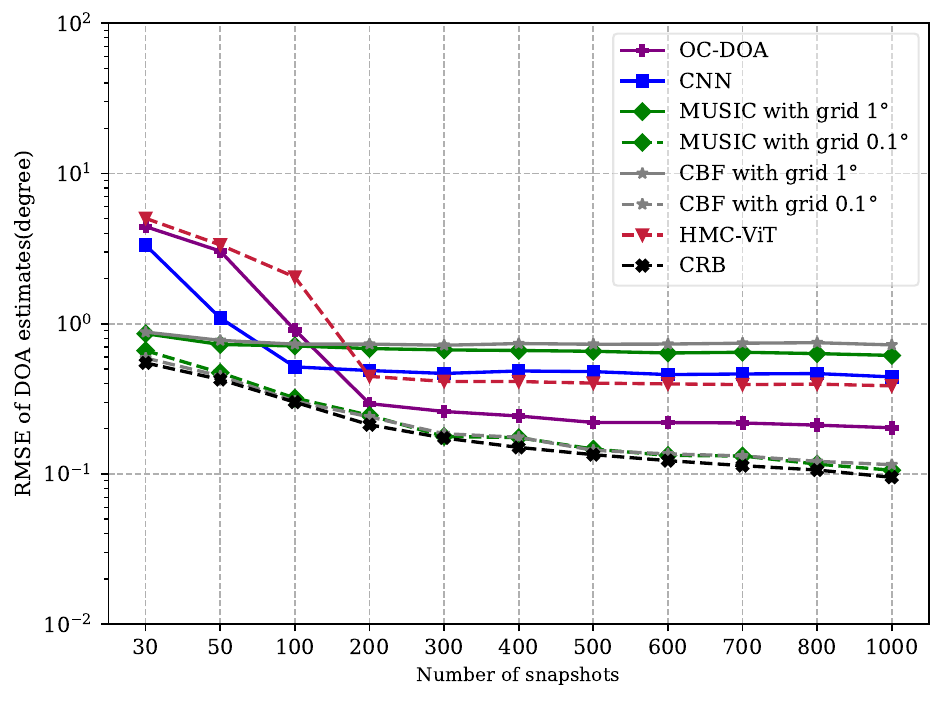}
        
        \vspace{-1mm}
        (b)
    \end{minipage}

    \vspace{-1mm}
    \caption{RMSE performance under the three-source scenario.
    (a) RMSE of DOA estimates versus SNR.
    (b) RMSE of DOA estimates versus number of snapshots.}
    \label{fig:three_source}
\end{figure}

\begin{figure}[!t]
\vspace{-1mm}
\centering

\begin{minipage}{\linewidth}
    \centering
    \includegraphics[width=0.95\linewidth]{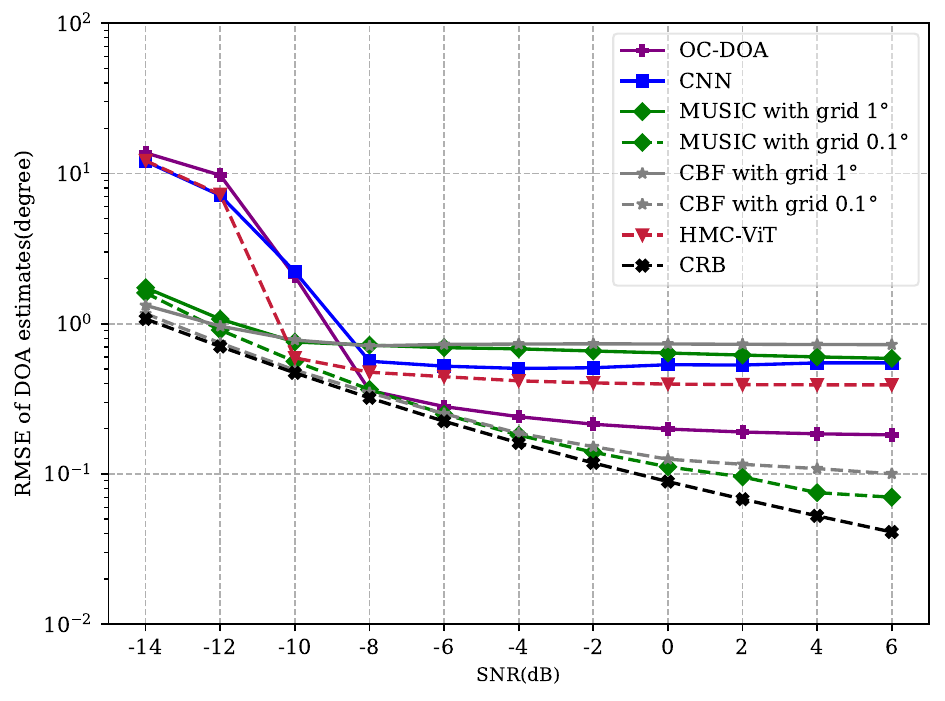}\\[-1mm]
    (a)
\end{minipage}

\vspace{2mm}

\begin{minipage}{\linewidth}
    \centering
    \includegraphics[width=0.95\linewidth]{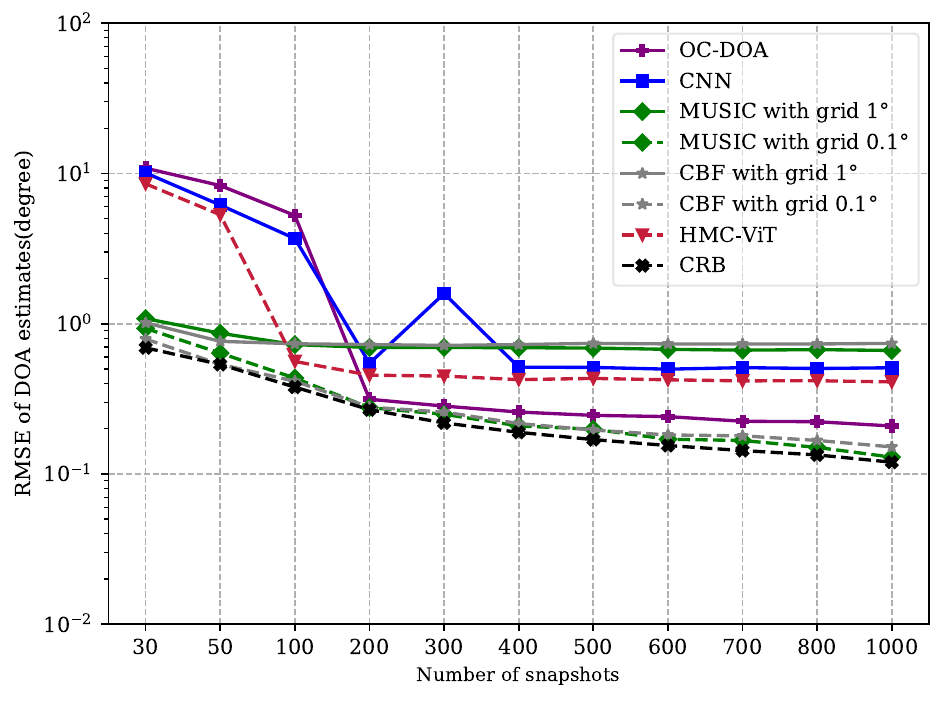}\\[-1mm]
    (b)
\end{minipage}

\vspace{-1mm}
\caption{RMSE performance under the four-source scenario.
(a) RMSE of DOA estimates versus SNR.
(b) RMSE of DOA estimates versus number of snapshots.}
\label{fig:four_source}
\vspace{-1mm}
\end{figure}

The RMSE  under the three-source and four-source scenarios are given in Figs.~\ref{fig:three_source} and ~\ref{fig:four_source}, respectively.

\subsubsection{RMSE Versus SNR under the three-source scenario}

From Fig.~\ref{fig:three_source}(a), the RMSEs
of most methods reduce
as the SNR increases. Among the DL-based
methods, OC-DOA
achieves the lowest RMSE under most tested SNR
conditions. It also
maintains lower RMSE than MUSIC and CBF with a
$1^\circ$ grid from approximately $-10$ dB
onward. At relatively high
SNRs, fine-grid MUSIC and CBF achieve lower RMSE,
while OC-DOA remains
stable at a relatively low estimation error level (about $0.18^\circ$). These
results demonstrate the good generalization ability
of OC-DOA when SNR is not lower than -10 dB in the three-source scenario.
\subsubsection{RMSE Versus number of snapshots under the three-source scenario}
As shown in Fig.~\ref{fig:three_source}(b), the
RMSE of OC-DOA decreases markedly as the number
of snapshots increases. Under limited snapshot conditions, its estimation performance is
relatively degraded, while from approximately
$N=200$ onward, OC-DOA achieves the lowest RMSE
among the DL-based methods and also outperforms
MUSIC and CBF with a $1^\circ$ grid. As the
number of snapshots further increases, OC-DOA
maintains a relatively low and stable RMSE,
demonstrating improved three-source DOA
estimation performance with increasing snapshot
support.

\subsubsection{RMSE Versus SNR under the four-source scenario}
By comparing Fig.~\ref{fig:four_source}(a) in the four-source scenario and Fig.~\ref{fig:three_source}(a) in the three-source scenario, we notice that the OC-DOA performs worse when the number of sources increases from 3 to 4, which is expected since the composite steering vector gets complicated with the increment of the number of sources. Nevertheless, the OC-DOA still outperforms other DL-based methods for most of the SNRs.

\subsubsection{RMSE Versus number of snapshots under the four-source scenario}

Similar to the above observation, by comparing Fig.~\ref{fig:four_source}(b) in the four-source scenario and Fig.~\ref{fig:three_source}(b) in the three-source scenario, we notice that the performance of the OC-DOA degrades when the number of sources increases from 3 to 4. It is noted that the CNN is unstable in the four-source scenario, as it gives a high estimation error when the number of snapshots is 300, as shown in Fig.~\ref{fig:four_source}(b).

Overall, the multi-source experiments demonstrate that OC-DOA can be effectively extended to both three-source and four-source scenarios. It achieves the best performance among the DL-based methods under most tested SNR and snapshot conditions, although its performance degrades under extremely low-SNR and limited-snapshot conditions, compared to the results in the two-source scenario in Section \ref{subsec:rmse_comparison}. 

\subsection{Computational Performance}
\label{subsec:Computational}

\begin{figure}[!t]
    \centering
    \includegraphics[width=\linewidth]{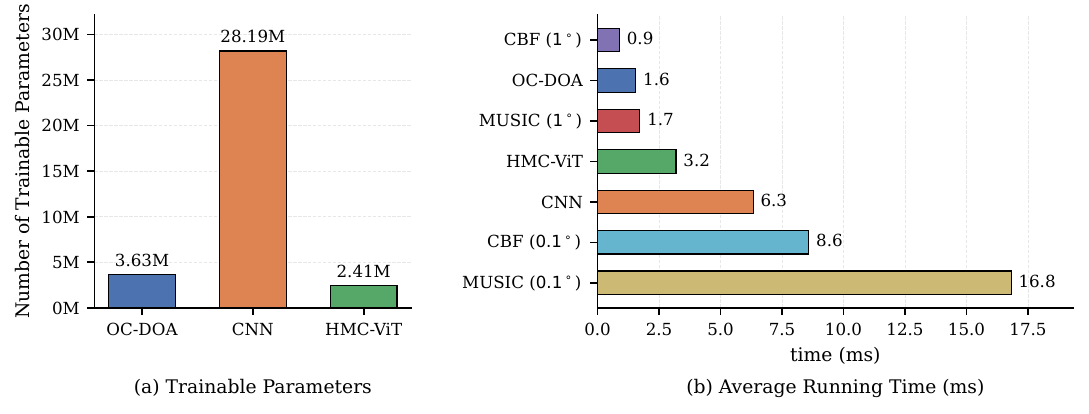}
    \caption{Number of trainable parameters and running time analysis}
    \label{fig:inference_time}
\end{figure}
To further evaluate the practical efficiency of the considered methods, their computational costs are compared in terms of inference time and model complexity. In the inference stage, all evaluated methods were executed on the same computer equipped with an AMD Ryzen 7 7840H processor using CPU-only computation, with $\mathrm{SNR}=0$ dB and $N=400$. Each method was independently executed over 100 trials, and the average running time per trial is reported in Fig.~\ref{fig:inference_time}. 

As shown in Fig.~\ref{fig:inference_time}(a), OC-DOA contains approximately 3.63 million trainable parameters, substantially fewer than the CNN baseline
(28.19 million) and only slightly more than HMC-ViT (2.41 million), indicating a relatively compact model architecture. The running-time comparison in Fig.~\ref{fig:inference_time}(b) shows that CBF with a $1^\circ$ grid achieves the shortest running time of 0.9 ms, followed by OC-DOA and MUSIC with a $1^\circ$ grid, which require 1.6 ms and 1.7 ms, respectively. HMC-ViT and CNN require 3.2 ms and 6.3 ms. Although HMC-ViT has fewer trainable parameters than OC-DOA, it requires a longer running time, indicating that parameter count alone does not fully characterize computational efficiency. This can be attributed to the more complex inference path of the Transformer architecture, which involves multi-head self-attention, feed-forward networks, and additional normalization and matrix operations. In contrast, OC-DOA primarily relies on linear projections and one-dimensional convolutions, resulting in a simpler inference pipeline. When the grid interval is refined from $1^\circ$ to $0.1^\circ$, the running time of CBF increases from 0.9 ms to 8.6 ms, while that of MUSIC increases from 1.7 ms to 16.8 ms, demonstrating the additional computational cost introduced by fine-grid spectral search. OC-DOA requires only 1.6 ms per trial and is approximately $10.5\times$ faster than MUSIC with a $0.1^\circ$ grid.

\subsection{Discussion}
\label{subsec:discussion}
The experimental results reveal several noteworthy trends that merit interpretation. Under most of the tested conditions, OC-DOA achieves the best performance among the evaluated DL-based methods, demonstrating its high DOA estimation accuracy. This advantage can be attributed to the physics-driven orthogonal coefficient supervision, which provides an effective learning target for noisy observations. By learning the mapping from noisy covariance observations to clean coefficients defined in a canonical array-manifold coordinate system, the predictor is guided toward DOA-related structural information rather than directly learning grid-dependent angular outputs.

Another noteworthy observation is that the RMSEs of CNN and HMC-ViT gradually converge to a similar level as the SNR or the number of snapshots increases, as shown in Figs.~\ref{fig:snr} and~\ref{fig:snapshots}. For the test DOAs of $-34.64^\circ$ and $-8.31^\circ$, the nearest points on the $1^\circ$
angular grid are $-35^\circ$ and $-8^\circ$,
corresponding to quantization errors of $0.36^\circ$ and $0.31^\circ$, respectively. The
corresponding grid-induced RMSE is therefore
\[
RMSE_{\mathrm{grid}}
=
\sqrt{
\frac{(0.36^\circ)^2+(0.31^\circ)^2}{2}
}
\approx 0.336^\circ.
\] which becomes increasingly influential as the effects of noise and limited snapshots are reduced. It is noted that $0.336^\circ$ matches the actual DOA estimation RMSE given by existing DL-based methods, as shown in the simulation results in Section \ref{subsec:rmse_comparison}. In contrast, the OC-DOA predicts orthogonal coefficients and subsequently recovers the DOAs in the continuous angular domain through ESPRIT. Therefore, its final DOA estimates are not directly constrained by a predefined angular grid, allowing OC-DOA to achieve higher estimation accuracy with an RMSE of about $0.18^\circ$, which is beyond the grid-induced limitation (i.e., $0.336^\circ$).

The superiority of MUSIC and CBF with a $0.1^\circ$ fine grid under ideal conditions does not diminish the value of OC-DOA. Yet, the OC-DOA outperforms MUSIC and CBF with the same $1^\circ$ grid. Moreover, it approaches the estimation accuracy given by the MUSIC with a $0.1^\circ$ grid at low SNRs, without relying on a fine angular search grid.

 As shown in Fig.~\ref{fig:inference_time}, the OC-DOA remains considerably more efficient than the fine-grid traditional methods while providing a favorable trade-off between computational efficiency and DOA estimation performance.

\section{Conclusion}
\label{sec:conclusion}

This paper proposes OC-DOA, a framework that employs a canonical orthogonal
coefficient supervision, orthogonal projection, and ESPRIT for high-accuracy off-grid DOA estimation. Rather than
directly predicting discretized spatial spectra or angular labels, the OC-DOA
learns the mapping from array covariance matrix-based input to orthogonal
coefficients defined with respect to a canonical orthogonal basis derived
from the sampled array manifold. The resulting supervision target has a
dimension of $2M$, which is determined by the physical array dimension
rather than the angle grid. A lightweight CNN with an output dimension of $2M$ is further developed by incorporating a linear projection layer and a
channel attention module to facilitate representation
alignment and discriminative feature extraction. Extensive simulations
demonstrate that OC-DOA avoids the  quantization limitation imposed by angular
grids and achieves improved estimation accuracy and robustness over the
evaluated DL-based methods under various challenging conditions.

The results demonstrate that improving DL-based DOA estimation does not
necessarily require increasing network complexity. Instead, redesigning the supervision
target itself provides an effective alternative. In particular, the
proposed orthogonal coefficient supervision offers a compact and physically
structured learning paradigm whose dimensionality does not increase with
finer angular discretization. Moreover, since the supervision strategy is
not restricted to a specific predictor architecture, it can potentially be
integrated with other learning architectures for DOA estimation.

Several limitations remain for future investigation. Since the current model
is trained exclusively on two-source scenarios, its performance degrades in
multi-source cases under very low SNR and limited-snapshot conditions.
Expanding the training data or employing fine-tuning strategies may improve
its scalability to more challenging multi-source scenarios. In addition,
although phase errors have been considered in this work, other hardware-induced
array imperfections, such as mutual coupling and sensor position perturbations,
will be investigated to further evaluate the practical robustness of OC-DOA.

\bibliographystyle{IEEEtran}
\bibliography{references}

\end{document}